\documentclass[compsoc,conference,a4paper,10pt,times]{IEEEtran}
\IEEEoverridecommandlockouts
\usepackage[colorlinks=true,urlcolor=black]{hyperref}
\def\BibTeX{{\rm B\kern-.05em{\sc i\kern-.025em b}\kern-.08em
    T\kern-.1667em\lower.7ex\hbox{E}\kern-.125emX}}

\usepackage{cite}
\usepackage{amsmath,amssymb,amsthm}
\usepackage{graphicx}
\usepackage{xcolor}
\usepackage{xspace}
\usepackage{enumitem}
\usepackage{algorithm}
\usepackage{algpseudocode}
\usepackage{tikz}
\usetikzlibrary{positioning, fit, backgrounds, arrows.meta}
\usepackage{url}
\usepackage{cleveref}
\usepackage{booktabs}

\usepackage{color}

\newtheorem{theorem}{Theorem}
\newtheorem{corollary}{Corollary}
\newtheorem{lemma}{Lemma}

\newtheorem{definition}{Definition}

\newcommand{\sys}{\textsc{Viper}\xspace}

\providecommand{\Dstar}{\Delta^{*}}
\providecommand{\Vmax}{V_{\max}}
\providecommand{\Cval}{\mathcal{C}}
\providecommand{\Fcli}{\mathcal{F}}
\providecommand{\tauN}{\tau_{N}}

\providecommand{\val}{\mathrm{value}}

\providecommand{\Aadv}{\mathcal{A}}
\providecommand{\Hcli}{\mathcal{H}}
\providecommand{\Tstar}{T^{*}}
\providecommand{\MDV}{\mathrm{MDV}}

\providecommand{\bal}{b}

\providecommand{\tol}{\mathrm{tol}}

\newif\ifnotes\notesfalse         
\ifnotes
  \newcommand{\ray}[1]{{\color{orange}[Ray: #1]}}
  \newcommand{\chris}[1]{{\color{blue}[Christos: #1]}}
  \newcommand{\za}[1]{{\color{red}[Zeta: #1]}}
\else
  \newcommand{\ray}[1]{}\newcommand{\chris}[1]{}\newcommand{\za}[1]{}
\fi

\newcommand{\com}[1]{}

\begin{document}

\title{VIPER: Scalable Volume Tracking for Economic Safety and
Accountability}


\author{
\IEEEauthorblockN{
Zeta Avarikioti\IEEEauthorrefmark{1},
Clemens Blum\IEEEauthorrefmark{2},
Daniel Mader\IEEEauthorrefmark{2},
Ray Neiheiser\IEEEauthorrefmark{3},
Christos Stefo\IEEEauthorrefmark{2}
}
\IEEEauthorblockA{\IEEEauthorrefmark{1}TU Wien and Common Prefix}
\IEEEauthorblockA{\IEEEauthorrefmark{2}TU Wien}
\IEEEauthorblockA{\IEEEauthorrefmark{3}Nanyang Technological University}
}




\maketitle

\begin{abstract}
Proof-of-Stake blockchains secure hundreds of billions of dollars. To protect these funds, they deter forks by slashing validators that sign conflicting blocks, yet each colluding validator risks only its own stake. Since a fork can double-spend far more, recent protocols cap the value that can be safely finalized within an attack window, measured as the gross sum of all transfers.
However, the gross sum overestimates the value at risk: a swap of equal value exposes nothing, and a chain of payments is at risk only once. As a result, these caps delay finality unnecessarily.

In this work, we present \sys, a protocol that finalizes the maximum volume that keeps double-spending unprofitable. To this end, we define the \emph{maximum double-spend value} (MDV) of a ledger and show that it equals the sum of the positive net positions of its clients. When honest clients release goods or services of equal value for the transfers they receive, the MDV bounds the gain of any coalition, up to bounded price fluctuations. \sys runs on top of consensus and finalizes a block only if every revertible part of the attack window has an MDV within the cap. We prove that a block finalized by \sys stays final and that no rule with this guarantee finalizes more.

On six months of Ethereum data, the MDV is $7\times$ to $20\times$ smaller than the gross sum for windows of 1 to 1{,}024 blocks. A protocol can thus finalize correspondingly more volume with the same stake. \sys applies to any protocol with a signed finality phase and can replace the gross sum in existing volume-bounded protocols.
\end{abstract}


\section{Introduction}
\label{sec:intro}

\subsection{Motivation}
A large share of today's digital assets runs on Proof-of-Stake (PoS) blockchains. Ethereum alone secures close to \$300 billion in secondary assets, such as stablecoins and assets on layer-2 protocols, on top of its native token~\cite{ethereumvalue}. It also processes trillions of dollars in transactions each year~\cite{ethereumvalue}. Most PoS blockchains build on classical Byzantine Fault Tolerant (BFT) consensus protocols~\cite{pbft,tendermint,hotstuff}. Their safety relies on the assumption that fewer than one third of the validators are Byzantine, while the rest are honest.

Requiring a supermajority of honest validators is a strong assumption. In practice, validators are profit-maximizing agents and may deviate from the protocol whenever doing so is profitable. We study one important instance of such a deviation, namely double-spending. 
 In a double-spend, a coalition of validators certifies two conflicting blocks and uses the same funds to pay a different client on each branch. Each client sees a valid certificate and delivers goods or services in return, but only one branch remains, so at least one client is left without its payment.

PoS protocols counter this threat with stake and slashing. Slashing relies on accountability: after a safety violation, accountable protocols identify the validators that signed conflicting blocks, so that their stake can be confiscated~\cite{polygraph,sheng2021bft,neu2021accountability,buterin2017casper}. Recovery protocols can further restore a single ledger after such a violation~\cite{sridhar2023bettersafesorryrecovering,gong2025recover,lewispye2025optimalfaulttolerance, roughgarden, zlb}. The threat of forfeiting their stake is intended to deter validators from equivocating.

However, accountability alone does not guarantee deterrence. Each colluding validator risks only its own deposit, whereas the value extracted through a fork can be much larger. If the gain from a fork exceeds the stake at risk, a coalition can profitably double-spend and leave the system~\cite{cobra}. Deterring such attacks therefore requires not only accountability, but also a bound on the value that a fork can extract. Such a bound keeps the gain below the stake at risk, and it provides a basis for reimbursing the clients harmed by an attack.

CoBRA~\cite{cobra} establishes this bound with a synchronous \emph{detection bound}: a correct validator learns of any fork that reverts one of its blocks within a known period $\Dstar$ after certifying it. Based on this assumption, CoBRA limits the value finalized within any window of length $\Dstar$, so that a double-spend is not profitable. A complementary approach limits the value finalized in each block. ZLB~\cite{zlb} and TRAP~\cite{trap} cap the total value of the outputs of a block and set the deposits of validators relative to this cap.



These approaches show the importance of bounding the value at risk, but their conservative caps also limit throughput and delay finality. Once a window reaches its cap, further blocks are finalized only after older blocks leave the window. A cap of one deposit is restrictive when the transfers of a single Ethereum block are already worth tens of millions of dollars (\Cref{sec:evaluation}).

The problem is that these caps are charged against the \emph{gross sum} of the transfers, which can substantially overestimate what a fork can actually extract. For instance, a swap on a decentralized exchange transfers equal value in both directions. If a fork discards the swap, neither party has released off-chain value against it. Similarly, suppose that $A$ pays $B$ \$100 and $B$ pays $C$ \$100 . If both payments are reverted, $B$ recovers exactly what it paid, so the value at risk is \$100 rather than \$200. \chris{check phrasing}


This raises a fundamental question: \emph{How much volume can a blockchain finalize while keeping double-spending unprofitable?}

\subsection{Our Contributions}
\noindent\textbf{Maximum double-spend value.} To answer this question, we first determine how much of the transfer volume in an attack window a fork can actually double-spend. We define the \emph{net spending position} of a client as the value that it sent minus the value that it received. We show that a fork can double-spend at most the sum of the positive net spending positions of the clients, rather than the gross sum of their transfers. In the example above, only $A$ has a positive net position, and the value at risk is \$100. We call this quantity the \emph{maximum double-spend value} ($\MDV$). When every on-chain transfer is accompanied by an off-chain exchange of equal value, the $\MDV$ bounds the gain of any coalition of validators and clients, also when a fork has several conflicting branches.

\vspace{10pt}\noindent\textbf{Challenges.} Bounding an exposure by net positions is well established in traditional finance. Clearing houses net the payments between banks, so that a bank that defaults can cause a loss of at most its net position rather than of all its payments~\cite{lamfalussy1990,kahn2001rtgs}. However, two challenges prevent a direct application of netting to blockchains. First, a clearing house protects against a known participant that fails to pay. A fork, in contrast, is caused by a coalition that may control any number of clients and decides which transfers to revert. We must therefore show that netting still bounds what such a coalition can gain.

Second, a clearing house settles all payments of a cycle at once, so the exposure only grows during the cycle. In a blockchain, blocks leave the attack window one by one, and the exposure of the remaining blocks can grow when an older block leaves. Suppose, for instance, that $A$ pays $B$ \$100 in one block and $B$ pays $A$ \$100 back in the next. Together, the two payments expose nothing. Once the first block leaves the window, however, only the repayment can still be reverted, and \$100 is at risk. It is therefore not enough to stop finalizing once a running total reaches the cap. Instead, the protocol must check every part of the window that a fork can still revert.

\vspace{10pt}\noindent\textbf{The \sys protocol.} We address both challenges with \sys, a Volume Indexing Protocol for Economic Reconciliation. \sys is a finalization protocol that each validator runs on top of consensus. It finalizes a block only if every part of the attack window that a fork can still revert has an $\MDV$ within a cap $\Vmax$. To do so efficiently, it updates the $\MDV$ incrementally as blocks enter and leave the window, and at every step it finalizes as many blocks as this condition allows.

To compare transfers in different tokens, \sys expresses their value in the native token, in which validators stake. Tokens with an observable price, such as stablecoins, are converted at a public reference price that tolerates bounded price fluctuations. Assets that cannot be priced, such as NFTs, become final only once they leave the attack window, when no fork can revert them anymore.

\vspace{10pt}\noindent\textbf{Applicability.}
\sys applies to any quorum-based protocol and, more generally, to any protocol with a signed finality phase, such as a longest-chain protocol or the sequencer of a layer-2 system. In such protocols, a coalition may fork the chain into more than two branches, each finalized by different correct validators. We bound the $\MDV$ of such a fork by the number of branches that the coalition can sustain, and we derive the capacity below which no fork is profitable.


\vspace{10pt}\noindent\textbf{Evaluation.} We implemented \sys in C++ and evaluate our prototype on six months of native Ethereum transfers and the twenty most popular ERC-20 tokens. The $\MDV$ of one epoch is $9\times$ smaller than its gross sum, and $20\times$ smaller over 1{,}024 blocks. With the same stake, a volume-bounded protocol can thus finalize correspondingly more volume. The computational overhead of \sys is small: a validator processes a block in about 1.5\,ms for a window of one epoch, compared with Ethereum's slot time of 12\,s.

\vspace{10pt}\noindent\textbf{Summary of contributions.} Our contributions are summarized as follows:
\begin{itemize}
\item We define the maximum double-spend value of a ledger, and we prove that it bounds the gain of any forking coalition when transfers are settled fairly.
\item We present \sys, a finalization protocol that keeps the $\MDV$ of every revertible part of the attack window within a capacity, and prove that no rule with this guarantee finalizes more.
\item We bound the $\MDV$ of a fork in quorum-based protocols and in any protocol with a signed finality phase, and we derive the capacity that makes a fork unprofitable.
\item We implement \sys and evaluate it on six months of Ethereum data, where the $\MDV$ is an order of magnitude smaller than the gross sum.
\end{itemize}

\subsection{Related Work}
\label{sec:related}

\vspace{6pt} \noindent\textbf{Byzantine and rational validators.} The BAR model~\cite{bar} first presented a State Machine Replication protocol with Byzantine, altruistic and rational participants. Later work on consensus with Byzantine and rational validators~\cite{amoussou2020rationals,lev2019fairledger,mcmenamin2021achieving} builds on this model. However, all of these works, assume that rational validators act independently and do not consider a coalition of validators that cooperates to double-spend against clients. Abraham et al.~\cite{abraham2006distributed,abraham2008lower} define solution concepts that tolerate coalitions of rational and Byzantine players, for secret sharing and multiparty computation. TRAP~\cite{trap} applies these concepts to single-shot consensus under partial synchrony in the same model. Its baiting strategy rewards rational validators for reporting the equivocations of their own coalition, which makes safety attacks unprofitable. However, TRAP achieves that by assuming a known gain of a disagreement. In SMR (that is multi-shot), blocks keep being finalized, and the gain of a fork has no such bound in partial synchrony~\cite{cobra,lewispye2025optimalfaulttolerance}. Assuming a synchronous bound, CoBRA~\cite{cobra}, bounds the value that validators finalize within each synchronous attack window by the deposit of a single validator, and measures this value as the gross sum of the finalized transfers. In contrast, allowing clients to communicate and assuming a synchronous network, Avarikioti et al.~\cite{smrgame} consider validators that are only Byzantine or rational, and replace honest validators with a single honest full node. Clients communicate through full nodes, wait $2\Delta$ before confirming a block, and freeze when they see conflicting certificates. \sys{} keeps the setting of CoBRA and replaces its gross sum with the value that a fork can actually double-spend.

\vspace{6pt}\noindent\textbf{Accountability and recovery.} Accountable protocols identify the validators that caused a safety violation~\cite{polygraph,sheng2021bft,shamis2022ia}, and ABC~\cite{abc} is a transformation which makes any Byzantine consensus protocol accountable. Neu et al.~\cite{neu2021accountability} show that no protocol is both accountably safe and live under dynamic participation, and resolve this with accountability gadgets. Tas et al.~\cite{tas2023bitcoin} checkpoint PoS chains on Bitcoin to make long-range attacks slashable, and Casper~\cite{buterin2017casper} slashes the deposits of validators who have provably equivocated. Recovery protocols restore a consistent ledger after a violation~\cite{sridhar2023bettersafesorryrecovering,gong2025recover,zlb}. Lewis-Pye and Roughgarden~\cite{lewispye2025optimalfaulttolerance} show that safety attacks cannot have a bounded rollback in partial synchrony, while, in synchrony, they bound the number of violations beyond the optimal resilience and roll back only transactions finalized within the previous $2\Dstar$. 


\vspace{6pt}
\noindent\textbf{Economic security.} A line of work studies when the cost of an attack exceeds its profit. Budish~\cite{budish2025trust} shows that the recurring cost of securing a blockchain must be large relative to the one-off value of attacking it, so this cost grows linearly with the value at stake. Budish et al.~\cite{roughgarden} ask when slashing can make attacks expensive without harming honest participants. They show that a proof-of-stake protocol can achieve this under synchrony against an adversary with less than two thirds of the stake, but not under partial synchrony once the adversary controls at least one third of the participants. Fanti et al.~\cite{fanti2019economics} value a PoS token by the transaction flow it serves, and compare the stake slashed in a double-spend with the volume the attack could steal. STAKESURE~\cite{stakesure} bounds the profit from corruption by the gross value of the transactions with off-chain effects, such as exchange deposits and bridge transfers. Transactors buy insurance in advance, and after an attack, slashed stake reimburses them up to their coverage. Durvasula and Roughgarden~\cite{restaking} extend the comparison of cost and profit to restaking, where losses cascade across services that share stake, and take the profit of attacking each service as given. In all of these works, the profit of an attack is either a given parameter or the gross value of the transactions at risk, as it is in CoBRA and ZLB. \sys{} computes this quantity: the value that a fork can actually double-spend, which on Ethereum is an order of magnitude below the gross sum, as we show.

\vspace{10pt}
\noindent\textbf{Netting and rate limits.} 
Clearing houses have used multilateral netting for decades to reduce the settlement exposure between banks, so that the loss when a participant defaults is bounded by its net position rather than by its gross payments~\cite{lamfalussy1990,kahn2001rtgs}. This is also applied in the context of settling interbank payments where client positions between the banks are netted. Deciding which payments to settle in this context is a discrete optimization problem~\cite{guntzer1998clearing}, which payment systems typically address with gridlock-resolution algorithms~\cite{bech2001gridlock}. Unlike gridlock resolution, \sys does not have to choose which transfers to settle as consensus fixes the order of the blocks and the rule only decides how long a prefix to finalize.

\section{Background and Preliminaries}
\label{sec:prelim}
\sys applies to any ledger of transfers for which a protocol seeks to bound the value that conflicting transactions can double-spend, and to derive incentive or reimbursement guarantees from this bound. For concreteness, we present \sys for quorum-based Proof-of-Stake protocols, whose background we recall in this section. We discuss how the technique generalizes in Section~\ref{sec:discussion}.

\subsection{Quorum-based State Machine Replication}
In state machine replication (SMR), clients submit transactions and $n$ replicas, called \emph{validators}, agree on a single global order for them. Each validator $i$ maintains a \emph{ledger} $L^i$ and extends it through a \emph{confirmation rule} $\Cval$ that maps its local view to the transactions it commits. The protocol must be \emph{safe}, meaning that no two correct validators commit different transactions at the same position, and \emph{live}, meaning that every valid transaction witnessed by all correct validators is eventually committed by every correct validator. 
Once a transaction is included in the ledger, the protocol outputs a certificate, which clients verify with their own confirmation rule $\Fcli$.

In quorum-based protocols, $n$ validators finalize a block once it gathers the votes of
a quorum of at least $q$ of them, over one or more phases. The resilience follows
from $n$ and $q$: With $n=3f+1$ and $q=2f+1$, the protocol tolerates $f$ Byzantine
validators under partial synchrony\footnote{In partial synchrony, after an unknown event called Global Stabilization Time (GST), every message is delivered within a known bound $\Delta$. Before GST, the network is asynchronous.} (e.g., PBFT~\cite{pbft}, HotStuff~\cite{hotstuff},
Tendermint~\cite{tendermint}), whereas $n=5f+1$ and $q=4f+1$ yield finality within a single round (e.g.,\cite{banyan, kudzu, alpenglow}).
We call the certificate formed by the quorum of the final phase a \emph{valid quorum certificate}, and a block that carries one is \emph{certified}. In these protocols, $\Cval$ and $\Fcli$ coincide: validators and clients both act on certified blocks.

\subsection{Rational Validators in Quorum-Based SMR}
The safety of quorum-based protocols relies on a quorum intersection argument: any two quorums of $q = 2f+1$ out of $n = 3f+1$ validators share at least $f+1$ validators, at least one of which is correct. A correct validator never casts final-phase votes for two conflicting blocks. Hence, with at most $f$ deviating validators, no two conflicting blocks can both be certified. This argument no longer holds once up to $k>0$ additional validators are \emph{rational}, i.e., they deviate whenever this is profitable. The intersection may then consist entirely of a coalition of Byzantine and rational validators, and conflicting blocks can be certified in parallel.

Such an attack, which we call a \emph{fork}, may become profitable because it allows a coalition to spend the same funds multiple times. For instance, in a double-spend, the coalition can spend its funds to client $c_1$ on one branch and to client $c_2$ on a conflicting branch, with both branches carrying valid quorum certificates. Each client observes a valid certificate, treats the corresponding payment as final, and delivers goods or services in return. Thus, if the coalition spends an amount $V$ on each of $i$ conflicting branches, it receives goods or services worth $iV$ while owning funds worth only $V$. The coalition's gain from the fork is therefore $(i-1)V$, i.e., $(i-1)$ times the amount spent on a single branch. Safety must instead be enforced through incentives: a validator's gain from forking must stay below its cost, namely the stake $D$ it loses once its equivocation is detected.



The gain of a fork thus depends on the value finalized on the conflicting branches before the fork is detected. In a partially synchronous network, conflicting branches may remain undetected for an unbounded period, so this value cannot be bounded~\cite{lewispye2025optimalfaulttolerance}. Several protocols~\cite{cobra,lewispye2025optimalfaulttolerance,sridhar2023bettersafesorryrecovering} therefore assume a known bound $\Delta$ on the message delay (i.e., synchrony) and use it in their finalization rules to limit the value that can be double-spent.


Suppose that correct validators broadcast every valid quorum certificate that they receive, and consider a correct validator that receives the certificate of a block at time $t$. Every correct validator holds this certificate by $t+\Delta$, and from then on it does not finalize a conflicting block. Thus, after creation of conflicting blocks with valid certificates, every correct validator witnessed both within $\Dstar=\Delta$. It then stops finalizing, and the validators that equivocated forfeit their stake. Consequently, a fork can revert only the blocks certified within the last $\Dstar$, a period that we call the \emph{attack window}, whereas older blocks are final.


It therefore suffices to bound the value that validators finalize within any attack window by a \emph{capacity} $\Vmax$. Clients must then act only on finalized blocks, so their confirmation rule $\Fcli$ no longer coincides with $\Cval$: a client accepts a block only once it carries finality votes from a quorum of $q$ validators. Provided that a coalition controls fewer than $q$ validators, at least one correct validator has then finalized the block. A coalition thus double-spends at most $\Vmax$ on each discarded branch, and the capacity is chosen so that this gain stays below the stake that the coalition forfeits. CoBRA~\cite{cobra}, for instance, follows this approach and expresses every transfer in the native token. It sums the value of all transfers finalized within the window and stops finalizing once this \emph{gross sum} reaches the deposit $D$ of a single validator. CoBRA shows that this capacity makes deviation unprofitable for rational validators. However, the gross sum overestimates the value that can actually be double-spent (on Ethereum) by more than an order of magnitude (\Cref{sec:evaluation}).

\section{Model and Problem Definition}
\label{sec:model}

A set of validators runs a state machine replication (SMR) protocol that serves as a payment system with a native token $\tauN$, in which validators stake. Clients may also exchange other tokens $\tau \neq \tauN$ among themselves. We assume the synchrony bound $\Delta$ of Section~\ref{sec:prelim}, so that validators detect a fork within $\Dstar=\Delta$. 

The gross sum of \Cref{sec:prelim} bounds the value that a fork can double-spend, but it overestimates this value. This raises a question independent of any one protocol: \emph{given the transfers finalized within an attack window, how much of their value can a fork actually double-spend?}



We answer this question by defining the maximum double-spend value (MDV), which we build in four steps. \Cref{sec:system-model} describes the ledgers and expresses every transfer in the native token. \Cref{sec:threat-model} describes the adversary and the effect of a fork. \Cref{sec:mdv} defines the MDV of a ledger and of a fork with several branches. Finally, \Cref{sec:volume-bounded} states the properties of a finalization rule that keeps the MDV within a capacity $\Vmax$.

\subsection{System model}
\label{sec:system-model}

\noindent\textbf{Ledgers and time.} A validator $p$ commits certified blocks in order, forming its local \emph{ledger} $L^p=b_1b_2\cdots$. We write $L^p[i:j]$ for the blocks $b_i,\dots,b_j$ and $L^p[:j]$ for the prefix that ends at $b_j$, and $P\subseteq L$ denotes that $P$ is a prefix of $L$. On top of $L^p$, the validator maintains a \emph{finalized ledger} $F^p\subseteq L^p$, which its finalization rule determines (\Cref{sec:volume-bounded}). Time proceeds in discrete rounds, and each validator measures time using its own local clock. Throughout, references to time refer to the local clock of the validator under consideration. At time $t$, the \emph{$\Dstar$--recent window} $L_t^{p,\Dstar}=b_i\cdots b_j$ of $p$ is the suffix of $L^p$ that consists of the blocks certified within the last $\Dstar$. When we consider a single validator, we omit the superscript $p$.

\vspace{6pt}
\noindent\textbf{Transfers.} Our concern is the movement of economic value, not transaction formats, so we reason about simple transfers. A \emph{simple transfer} $tx = (u, v, \tau, c)$ states that client $u$ sends $c$ units of token $\tau$ to client $v$. Complex transactions, such as multi-input and multi-output transactions, smart-contract calls, or swaps, can be expressed as collections of simple transfers (\Cref{sec:discussion}). Transactions that move no asset between clients carry no value and are ignored.

To compare transfers in different tokens, we express their value in the native token, which is also the unit of the stake. We distinguish three types of transfers, according to how reliably their value can be expressed in this unit. 
\begin{itemize}
\item \emph{Type 1: the native token $\tauN$}, e.g., ETH on Ethereum.
\item \emph{Type 2: priced tokens.} Fungible tokens whose price in the native token is observable, such as stablecoins, wrapped assets, and ERC-20 tokens with liquid markets.
\item \emph{Type 3: unpriced transfers.} All remaining transfers, e.g., NFTs, illiquid tokens, and contract interactions whose economic effect cannot be priced. Their value depends on the client that receives them, and we discuss how to handle them in \Cref{sec:discussion}.
\end{itemize}



\vspace{6pt}
\noindent\textbf{Reference price.}  To value a Type-2 token against the native stake, we assume
a public mapping known to all participants $a_\tau(t)\in\mathbb{R}_{\ge 0}$, which converts the value of one unit of $\tau$
in $\tauN$ at time $t$. For
the native token $a_{\tauN}(t)=1$ for any time $t$.

However, we cannot guarantee that parties value a token exactly at this mapping. That is because valuations
are taken at different moments and by different parties: a client values a transfer when it
agrees to the exchange, a validator values it when the transfer appears in its mempool,
and two validators may observe the transaction at different times. We assume transaction gossip among
honest parties, so under the synchronous bound a transfer reaches every honest party
within $2\Delta$\footnote{It takes $\Delta$ for the transfer to reach the honest validators
from the client, and a further $\Delta$ for the validators to gossip it among
themselves, so that even a transfer a malicious client reveals to only a few
validators is known to all within $2\Delta$.}. Every moment at which an honest party
values the transfer therefore lies within a $2\Delta$ span of every other.

We bound the price difference over any $2\Delta$ window with a per-token fluctuation. For each
Type-2 token $\tau$ there is a tolerance $\rho_\tau\ge 0$ such
that the reference price moves by at most $\rho_\tau$ over any interval of
length $2\Delta$: $|t_1 - t_2| \le 2\Delta \;\Longrightarrow\; | a_\tau(t_1) - a_\tau(t_2)| \le \rho_\tau$. The fluctuation is per token and can be decided by the protocol designer. For example, the fluctuation can be near zero for a stablecoin but larger for a volatile token.   \za{where is this value declared? how does the client know?}

\begin{definition}[Value of a transfer]
\label{def:volume-measure}
The \emph{value} of a Type-1 or Type-2 transfer $tx=(u,v,\tau,c)$ is $\val(tx)=c\,(a_\tau+\rho_\tau)$ in units of $\tauN$, where $a_\tau$ is the reference price of $\tau$ at the $2\Delta$ window. 
\end{definition}

We write $\Tstar(L)$ for the transfers of a ledger $L$ that clients accept, with every Type-1 or Type-2 transfer $(u,v,\tau,c)$ replaced by $(u,v,\val(tx))$. All quantities below are functions of $\Tstar(L)$.

\subsection{Threat model}
\label{sec:threat-model}
The adversary controls a coalition of Byzantine and rational validators (\Cref{sec:prelim}), as well as an arbitrary number of clients. We refer to this coalition of validators and clients collectively as the \emph{colluding (or adversarial) set}. Its goal is to double-spend by creating conflicting branches, each containing blocks with valid certificates. We refer to such an event as a \emph{fork}.

\vspace{6pt}
\noindent\textbf{The effect of a fork.} A fork produces conflicting branches that might agree on a common prefix. We let $L_1,\ldots,L_i$ denote the parts of the branches after this prefix, since only their transfers are at risk (and not of the common prefix). Eventually at most one branch survives, and the transfers of the other branches are undone: clients lose the on-chain receipts of these transfers. However, a fork cannot undo the off-chain value that a client released in exchange for a transfer on a discarded branch. 

To relate the loss of honest clients to the transfers of a discarded branch, we assume \emph{fair settlement}: for every transfer $tx=(u,v,\tau,c)$ between an honest and a colluding client, the recipient $v$ releases off-chain value $c\cdot p$ to the sender $u$, where $p$ is the price of $\tau$ at which the honest client values the transfer bounded by $\val(tx)$ (Definition~\ref{def:volume-measure}). The \emph{gain} of the coalition from a fork is the off-chain value that it collects from honest clients against transfers of the discarded branches, minus the off-chain value that it releases to them. 

We note that valuing transfers at $\val(tx)$ never understates a transfer that the coalition sends, but it may overstate one that the coalition receives by up to $2\rho_\tau c$ (so the MDV may understate the actual gain). The gain can therefore exceed the $\MDV$ of the discarded transfers $S$ by at most $\tol(S)=2\sum_{(u,v,\tau,c)\in S}\rho_\tau c$, so validators add $\tol(S)$ to $\MDV(S)$ whenever they compare it with $\Vmax$. For readability, we state the rule and its proofs for the $\MDV$ alone. This is exact when $\rho_\tau=0$ for every token, as for the native token and in our evaluation. \chris{check this also tomorrow}


\subsection{The maximum double-spend value}
\label{sec:mdv}

To understand the meaning of $\MDV$, suppose a fork discards a suffix $L'$ of a
ledger $L$: a conflicting branch replaces $L'$, so the payments recorded in it no
longer hold. All transfers in the discarded part $L'$ are undone, and clients lose
their on-chain receipts for those transactions. What the fork cannot undo, however,
is the off-chain value that a client may have already released in exchange for a
payment recorded in $L'$. The maximum double-spend value captures the largest total
off-chain value that a fork can cause honest clients to lose in this way.

To formalize $\MDV$, we define the quantities below over the discarded part $L'$; to keep
the notation simple we write $L$ for it, understanding that a fork may discard any
suffix $L'$, to which the same definitions apply. We first define the net spending
of clients, that is, the value a client has sent minus the value it has received on $L$.

\vspace{10pt}
\noindent\textbf{Net spending.} For a client $w$, we define:
\[
  \mathrm{out}(w)=\sum_{(w,\cdot,y)\in\Tstar(L)} y,
  \qquad
  \mathrm{in}(w)=\sum_{(\cdot,w,y)\in\Tstar(L)} y,
\]
the value it sends and the value it receives, and we call
$\bal(w)=\mathrm{out}(w)-\mathrm{in}(w)$ its \emph{net spending} across $L$. Thus $\bal(w)>0$
means that $w$ has sent more value than it has received, while $\bal(w)<0$ means
that it has received more than it has sent. If the ledger is discarded, a client
with negative net spending has, in effect, received a surplus of value on-chain. This surplus is the off-chain value that the adversarial clients could have
extracted through the discarded transactions.

\vspace{10pt}
\noindent\textbf{Worst case decomposition.} The gain of a fork for the malicious clients is the
value lost by honest clients.  However, the protocol cannot distinguish honest
clients from clients colluding with the adversary. We therefore consider the worst
case over all possible partitions $R=(C,\Aadv,\Hcli)$ of the client set appearing in $L$, which we denote by $C$, into a colluding set of adversarial clients $\Aadv$
(which may include the validators themselves, acting as clients) and a set of honest
clients $\Hcli$.

For a given partition $R$, the honest loss, and hence the fork's gain, is the net value
transferred from $\Aadv$ to $\Hcli$: the value that adversarial clients send to
honest clients, minus the value that honest clients send to adversarial clients. Formally, the gain of fork in $L$ over $R$ is:
\begin{equation}
\label{eq:bR}
  B^{R}(L)
  =
  \sum_{\substack{(u,v,y)\in\Tstar(L)\\
                  u\in\Aadv,\,v\in\Hcli}} y
  -
  \sum_{\substack{(u,v,y)\in\Tstar(L)\\
                  u\in\Hcli,\,v\in\Aadv}} y.
\end{equation}

\begin{definition}[Maximum double-spend value]
\label{def:mdv}
The maximum double-spend value is defined over the decomposition $R$ that maximizes the value $ B^{R}(L)$, in particular: $\MDV(L)=\max_{R= (C, \Aadv,\Hcli)} B^{R}(L)$.

\end{definition}





So far, we have defined $\MDV$ for a single ledger. We now extend it to a fork with several conflicting ledgers and bound it by the $\MDV$ of the individual ledgers. In particular, a fork with branches $L_1,\ldots,L_i$ discards all branches, except one. To compute the total $MDV$ of the fork, we let $C$ be the set of clients that appear in any branch, and we take the worst case over the surviving branch $L_s$ and the partition $R$ of $C$.

\begin{definition}[Maximum double-spend value of a fork]
\label{def:mdv-fork}
The \emph{maximum double-spend value} of a fork with branches $L_1,\ldots,L_i$ is
$\MDV(L_1,\ldots,L_i)=\max_{s}\,\max_{R}\,\sum_{j\neq s}B^{R}(L_j)$.
\end{definition}

When the surviving branch is empty, this definition reduces to the single-ledger value: $\MDV(L,\emptyset)=\MDV(L)$.

\subsection{Volume-bounded finalization}
\label{sec:volume-bounded}

We introduce a finalization rule that bounds the maximum double-spend value a fork can
expose, ensuring that $\MDV$ remains up to some capacity $\Vmax$. The finality rule runs on top of a quorum-based SMR that outputs blocks with valid quorum
certificates. We consider the case where the SMR is live, i.e, blocks with valid certificates are output, and assume no safety violation has yet
occurred.  We assume a synchronous network where the window $\Dstar$ is the period a fork may remain undetected; in
probabilistic networks the guarantee holds only probabilistically, and the rule extends beyond quorum based SMR protocols to any protocol which supports a PKI,  including layer-2 systems, as an additional finality phase. We discuss this in Section~\ref{sec:discussion}.

We work in the local view of a validator $p$, which finalizes a prefix
$F^p\subseteq L^p$ of its ledger, and drop the superscript $p$ where it is clear by context. A
fork reverts some of the finalized blocks; we call such a set a \emph{revertible part}
and denote by $\mathcal{R}^p_t$ the revertible part at time $t$. We require the finality rule to satisfy
three properties, at all times $t$:
\begin{enumerate}[label=(\roman*),leftmargin=2.2em]
  \item \textnormal{\textsc{Volume bound}:}\enspace every revertible part
    $S\in\mathcal{R}^p_t$ has $\MDV(S)\le\Vmax$;
  \item \textnormal{\textsc{Optimality}:}\enspace $F^p$ is the longest prefix
    satisfying the volume bound;
  \item \textnormal{\textsc{Irrevocability}:}\enspace $F^p$ only grows with time: a
    finalized block is never removed from $F^p$.
\end{enumerate}
We call a protocol whose validators finalize this way \emph{volume-bounded SMR with
capacity $\Vmax$}.

We now identify the revertible part $\mathcal{R}^p_t$. In particular, it consists of the suffixes of $L_t^{\Dstar}=b_i\cdots b_j$, i.e., blocks certified within the last $\Dstar$ rounds. As time passes, new blocks enter this interval while older blocks expire. Since a fork may start from any block in this interval, any of its suffixes may become revertible. Validators must therefore ensure that, regardless of which block a fork starts from, the resulting revertible suffix has $\MDV\leq\Vmax$.

More formally, let $F^p\cap L_t^{\Dstar}$ denote the finalized blocks that are $\Dstar$-recent. The revertible parts are precisely its suffixes:
\[
  \mathcal{R}^p_t
  =
  \bigl\{\, S : S \text{ is a suffix of } F^p\cap L_t^{\Dstar} \,\bigr\}.
\]
Accordingly, the volume bound requires that $\MDV(S)\leq\Vmax$ for every suffix $S$ of $F^p\cap L_t^{\Dstar}$.

\section{\sys}
\label{sec:viper}

In this section, we describe how \sys{} computes $\MDV$ over a sliding window, as new
blocks arrive and older blocks leave the window, so that $\MDV$ never exceeds the
capacity $\Vmax$. The algorithm is presented in Algorithm~\ref{alg:viper} and the proofs
in Section~\ref{sec:analysis}.

\vspace{10pt} \noindent\textbf{The sliding window rule.} Recall from Section~\ref{sec:volume-bounded} that a fork may start from any block certified within the last
$\Dstar$. A validator may therefore finalize a block only if every suffix that a fork could revert, ending at that block, stays within $\Vmax$. We call such a block admissible.

\begin{definition}[Admissible block]\label{def:slide}
Let $L_t^{\Dstar}=b_i\ldots b_j$ be the suffix of blocks that are
$\Dstar$--recent at local time $t$. A block $b_k\in L_t^{\Dstar}$ is \emph{admissible} at time $t$ if $\MDV\bigl(b_m\cdots b_k\bigr)\le\Vmax$ for
every $m\le k$ with $b_m\in L_t^{\Dstar}$. Moreover, every block that is no longer $\Dstar$--recent is admissible.
\end{definition}



This gives the \emph{sliding-window rule}: at every time $t$, the validator finalizes the longest admissible block, if there is one. This rule realizes the three properties of a volume-bounded finalization (Section~\ref{sec:volume-bounded}):
it keeps every revertible suffix within $\Vmax$ (\textsc{volume bound}), it finalizes the
longest block the bound allows (\textsc{optimality}), and it only extends the finalized
ledger (\textsc{irrevocability}). Observe that it checks the $\MDV$ of every sub-ledger
$b_m\cdots b_k$ ending at a candidate finalization block $b_k$; thus, whichever block a
fork starts from, the $\MDV$ of the sub-ledger it exposes is bounded by $\Vmax$.

The next question is how to implement the sliding-window rule while $L_t^{\Dstar}$ changes. To this end, we first show how to compute the $\MDV$ of on a fixed ledger $L$ and then proceed with computing $\MDV$ as the suffix $L^{\Dstar}$ changes. 

\vspace{10pt} \noindent\textbf{Computing $MDV$ on a static ledger.}
\Cref{def:mdv} takes a maximum over all partitions of the clients into colluding and honest ones, and there are exponentially many such partitions. Computing the partition which maximizes the double-spend value, however, has a simple closed form: we can simply use the net spending of clients to compute the $MDV$.

In particular, for every ledger $L$, it holds that: $$\MDV(L)\;=\;\sum_{w}\max\bigl(-\bal(w),0\bigr)\;=\;\sum_{w}\max\bigl(\bal(w),0\bigr).$$

We prove that in \Cref{sec:analysis} (\Cref{lem:closed}) and give the intuition here. Fix a partition $R$. A transfer between two honest clients cancels in $B^{R}(L)$, since one honest client receives what another sends, and so does a transfer between two colluding clients. What remains is the net value that crosses from the colluding to the honest clients, which is the sum of $-\bal(w)$ over the honest clients. This sum is largest when the honest clients are exactly those with $\bal(w)<0$, i.e., the clients that received more than they sent. Adding any other client to the honest set can only lower the sum. 


Recomputing the $\MDV$ of every relevant sub-ledger from scratch whenever a new
block arrives requires repeatedly processing the entire window. Instead, we aim to maintain the $\MDV$ incrementally by updating the balances of only the
clients affected by blocks entering or leaving the window.

\vspace{10pt} \noindent\textbf{Strawman approach.} The natural approach is to keep the longest prefix of $L_t^{\Dstar}$ within the capacity
$\Vmax$ and extend it as the window changes. When blocks become $\Dstar$--old, we check
how much capacity is freed by removing these blocks and only append new blocks if there
is enough capacity. In that way, we avoid the checks for all the sub-ledgers
$b_m\cdots b_k$ and only check the changes due to the blocks that arrive and leave.

\begin{figure}[t]
\centering
\resizebox{\columnwidth}{!}{%
\begin{tikzpicture}[
  blk/.style={draw,minimum width=1.55cm,minimum height=0.75cm,font=\small,align=center},
  gone/.style={blk,draw=black!35,fill=black!4,densely dashed,text=black!50},
  lbl/.style={font=\small,align=left},
  win/.style={draw=black,thick,rounded corners=2pt,inner xsep=4pt,inner ysep=5pt}]
\node[lbl,anchor=east] at (-1.0,0) {time $t$};
\foreach \i/\tx in {0/{$b_1$\\$A\!\to\!B$: 5},1/{$b_2$\\$B\!\to\!A$: 5},2/{$b_3$\\$C\!\to\!D$: 5}}
  \node[blk] (a\i) at (1.8*\i,0) {\tx};
\begin{scope}[on background layer]\node[win,fit=(a0)(a2)] (wa) {};\end{scope}
\node[lbl,right=6pt of wa] {$\MDV = 5 \le \Vmax$\\all three finalized};
\node[lbl,anchor=east] at (-1.0,-1.45) {time $t'$};
\node[gone] (c0) at (0,-1.45) {$b_1$\\$A\!\to\!B$: 5};
\node[blk] (c1) at (1.8,-1.45) {$b_2$\\$B\!\to\!A$: 5};
\node[blk] (c2) at (3.6,-1.45) {$b_3$\\$C\!\to\!D$: 5};
\begin{scope}[on background layer]\node[win,fit=(c1)(c2)] (wc) {};\end{scope}
\node[lbl,right=6pt of wc] {$\MDV = 10 > \Vmax$\\bound violated};
\node[font=\scriptsize,below=2pt of c0] {leaves the window};
\end{tikzpicture}}
\caption{Why a running total is not enough, with $\Vmax=8$. At time $t$, the transfers of $b_1$ and $b_2$ cancel, and the window has an $\MDV$ of 5. Once $b_1$ leaves the window, the finalized suffix $b_2b_3$ has an $\MDV$ of 10, although no new block was finalized.}
\label{fig:strawman}
\end{figure}
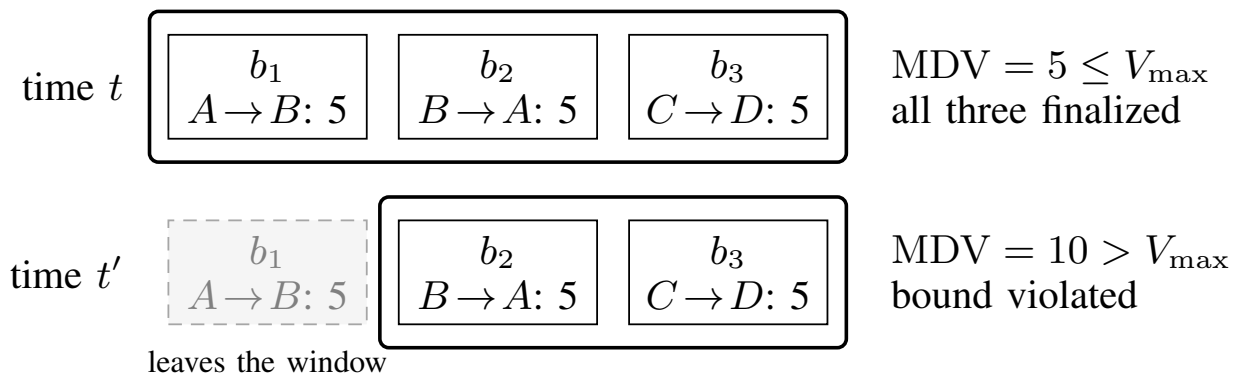
However, this approach is incorrect because removing a block can increase the
$\MDV$ of the remaining suffix, leading to less space, rather than more space. For
example (\Cref{fig:strawman}), suppose $\Vmax=8$ and the current suffix at some time $t$ contains three blocks:
$b_1=[(A,B,5)]$, $b_2=[(B,A,5)]$, $b_3=[(C,D,5)]$. The transfers in $b_1$ and $b_2$
cancel each other. Consequently, $\MDV(b_1b_2b_3)=5\le 8$, and a validator that uses the
proposed rule finalizes all three blocks. However, once $b_1$ expires (because it is
$\Dstar$-old), the remaining suffix consists of $b_2$ and $b_3$, for which
$\MDV(b_2b_3)=10>8$. At that point, $b_2$ and $b_3$ have already been finalized, although
their $\MDV$ exceeds the capacity. This approach therefore breaks the volume bound, since
a revertible suffix of the finalized ledger now exposes $\MDV>\Vmax$.


We therefore cannot
avoid checking all the sub-ledgers $b_m\cdots b_k$, which we will however do efficiently with dynamic
programming. To this end, we first define the operations of adding and removing a set of
blocks.

\begin{figure}[t]
\centering
\begin{tikzpicture}[x=1mm, y=1mm,
  blk/.style={draw, minimum width=9mm, minimum height=6mm, font=\footnotesize},
  fin/.style={blk, fill=black!12},
  old/.style={blk, dashed, draw=black!45, text=black!45},
  new/.style={blk, very thick},
  lab/.style={font=\scriptsize, align=center}]
  \node[old] at (0,0)    {$b_2$};
  \node[fin] at (10.5,0) {$b_3$};
  \node[fin] at (21,0)   {$b_4$};
  \node[fin] at (31.5,0) {$b_5$};
  \node[new] at (42,0)   {$b_6$};
  \node[lab, anchor=east] at (-5.5,0) {time $t'$};
  \draw[rounded corners=2pt, thick] (5.2,3.8) rectangle (47.3,-3.8);
  \node[lab, anchor=south] at (21,4.3) {finalized, held in $(M,g)$; tip $=b_5$};
  \node[lab, anchor=north] at (0,-4.3)  {(i) $\Dstar$-old:\\undo in $(M,g)$};
  \node[lab, anchor=north] at (21,-4.3) {window $L^{\Dstar}_{t'}$};
  \node[lab, anchor=north] at (42,-4.3) {(ii) candidate:\\add to copy};
  \draw[|-|, semithick] (6,-14.7)  -- (46.5,-14.7);
  \node[lab, anchor=east] at (4.5,-14.7) {$\hat g=\MDV(b_3\cdots b_6)\le\Vmax$?};
  \draw[|-|, semithick] (16.5,-18.9) -- (46.5,-18.9);
  \node[lab, anchor=east] at (4.5,-18.9) {$\MDV(b_4\cdots b_6)\le\Vmax$?};
  \draw[|-|, semithick] (27,-23.1) -- (46.5,-23.1);
  \node[lab, anchor=east] at (4.5,-23.1) {$\MDV(b_5 b_6)\le\Vmax$?};
  \draw[|-|, semithick] (37.5,-27.3) -- (46.5,-27.3);
  \node[lab, anchor=east] at (4.5,-27.3) {$\MDV(b_6)\le\Vmax$?};
  \node[lab, anchor=north, text width=78mm, align=left] at (15,-31)
     {.};   
\end{tikzpicture}
\caption{One step of \sys{} (\Cref{alg:viper}). When the certified block $b_6$ arrives at time $t'$, block $b_2$ is $\Dstar$-old and leaves the window. Since $b_2$ was finalized, its transfers are removed from $(M,g)$ (line~17). The candidate $b_6$ is added to a copy of $(M,g)$, which yields $\MDV(b_3\cdots b_6)$ (line~25). \sys{} then removes $b_3$, $b_4$ and $b_5$ from the copy one at a time and checks every suffix that ends at $b_6$ against $\Vmax$ (lines~30--34). Each step changes the net spending only of the clients in the block it adds or removes (Lemma~3).}
\label{fig:step}
\end{figure}
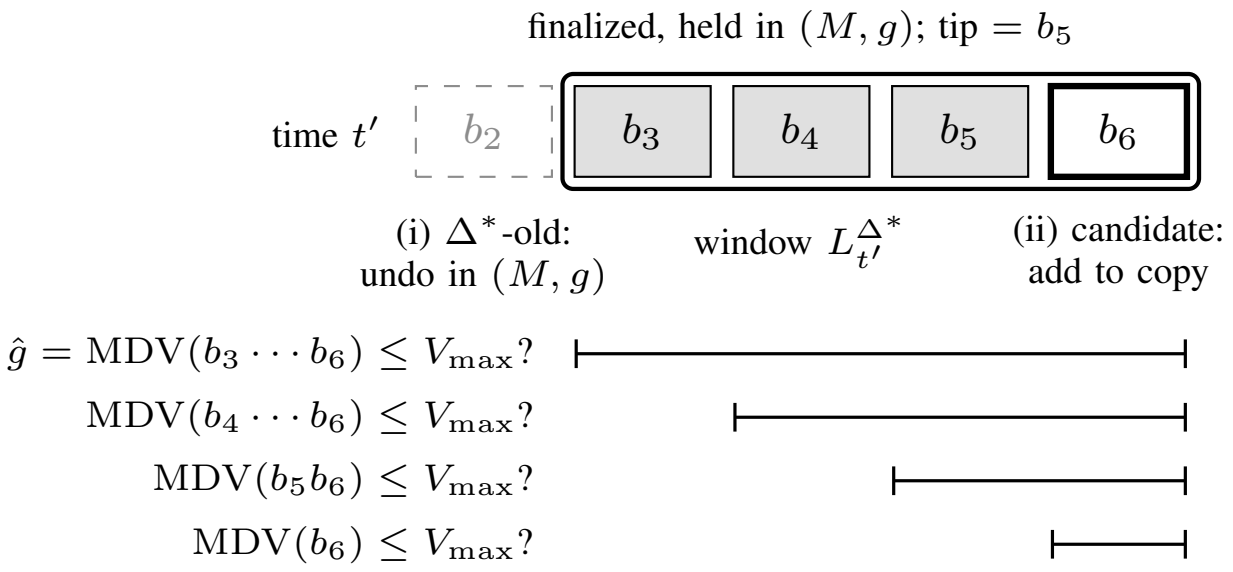

\vspace{10pt} \noindent\textbf{Removing and adding blocks recursively.}
Recall that adding a transfer $(u,v,c)$ raises the net spending of $u$ by $c$ and lowers
that of $v$ by $c$; removing it reverses both changes. The \emph{net change} of a client
$w$ over $S$ is the value it sends minus the value it receives in $S$:
\[
\delta_S(w)=\sum_{(w,v,c)\in S}c-\sum_{(u,w,c)\in S}c.
\]
Let $A(S)$ be the set of clients appearing in at least one transaction in $S$. Adding the
blocks of $S$ to a ledger $L$ updates the balance of every client $w\in A(S)$ from
$b(w)=M[w]$ to the new balance $b_a'(w)=M[w]+\delta_S(w)$, and removing them sets
$b_r'(w)=M[w]-\delta_S(w)$. Since $\MDV(L)=\sum_w\max(b(w),0)$ by Lemma~1, only the terms of
the clients in $A(S)$ change, so we update $\MDV$ incrementally,
$\MDV(L\cup S)=\MDV(L)+\mathrm{add}(S)$ and $\MDV(L\setminus S)=\MDV(L)+\mathrm{remove}(S)$,
where each operation sums, over the affected clients, the change in contribution from the
old balance $b(w)$ to the new balance $b'(w)$:
\begin{align}
\mathrm{add}(S)&=\sum_{w\in A(S)}\bigl(\max(b_a'(w),0)-\max(b(w),0)\bigr),\label{eq:add}\\
\mathrm{remove}(S)&=\sum_{w\in A(S)}\bigl(\max(b_r'(w),0)-\max(b(w),0)\bigr).\label{eq:remove}
\end{align}
\Cref{fig:step} illustrates one such step.

\vspace{10pt} \noindent\textbf{Applying this to our algorithm.}
Coming back to our algorithm, we now use the two operations we defined to implement the
sliding-window rule as the ledger grows. Suppose the suffix $L_t^{\Dstar}=b_i\ldots b_j$
is the last suffix for which the validator computed the $\MDV$, at local time $t$. There,
the validator keeps the balance map $M$ of the clients on the window
(line~\ref{ln:M}), the last block $b_k$ it has finalized --- which we also call the
$\mathrm{tip}$ of the finalized ledger (line~\ref{ln:F}) --- and the respective window's
$\MDV$ charge $g=\MDV(b_i\ldots b_k)$. At some time $t'>t$ a new certified block arrives
(line~\ref{ln:upon}) and is appended to the window (line~\ref{ln:push}). Let
$S_a=\{b_{k+1},\ldots\}$ be the set of blocks that are certified but not finalized, and
$S_r=\{b_i,\ldots\}$ the set of blocks that are now $\Dstar$--old
($S_r=\emptyset$ if none of them is $\Dstar$--old). The validator updates $(M,g)$ and
checks whether to finalize more blocks as follows.

\emph{(i) Removing the $\Dstar$-old blocks} (lines~\ref{ln:agewhile}--\ref{ln:ageend}). The
validator finalizes all blocks in $S_r$ as they are now $\Dstar$--old (its valid certificate was output more than $\Dstar$ ago). For each such block
that was already finalized by the finality rule, it applies $\mathrm{remove}(\cdot)$ through
$\textsc{Apply}(\cdot,-1)$ (line~\ref{ln:ageapply}) to both update the balance map $M$, by
undoing its transfers, and update the $\MDV$ charge, $g\leftarrow g+\mathrm{remove}(S_r)$. On the contrary, any block that was not yet finalized is finalized now (line~\ref{ln:agefin}). When $\mathrm{remove}(S_r)<0$, removing $S_r$ frees the capacity previously occupied by those blocks, leaving $\Vmax-g$ units of capacity available for finalizing additional blocks. The validator uses this freed capacity as follows.

\emph{(ii) Finalizing as far as the rule allows} (lines~\ref{ln:ffor}--\ref{ln:fend}). The
validator then extends its finalized ledger forward, starting from the first unfinalized
block after the $\mathrm{tip}$ (line~\ref{ln:ffor}), and finalizes up to the furthest
block in $S_a$ that passes the sliding-window rule. By Definition~\ref{def:slide}, it may
finalize a block $b$ only if every suffix $b_m\cdots b$ ending at it is within $\Vmax$. To
apply the rule to a candidate $b$, the validator first applies $\mathrm{add}(b)$ through
$\textsc{Apply}(\cdot,+1)$ and obtains
$\hat g=g+\mathrm{add}(b)=\MDV(b_s\ldots b)$, where $b_s$ is the
oldest block of the live window. If $\hat g\le\Vmax$, it also checks the $\MDV$ of all the
subledgers $b_m\cdots b$ by applying $\textsc{Apply}(\cdot,-1)$ one block at a time, starting from
the oldest of the window (lines~\ref{ln:peelfor}--\ref{ln:peelend}): removing $b_s$ leaves
$\MDV(b_{s+1}\ldots b)$, the next removal leaves $\MDV(b_{s+2}\ldots b)$, and so on down to
$\MDV(b)$, each checked against $\Vmax$ (line~\ref{ln:peelcheck}). The block $b$ is
finalized if $\hat g$ and the charge of every subledger $b_m\cdots b$ stays within $\Vmax$; the validator
finalizes $b$ and updates its map of net spending balances along with the $MDV$ charge to now reflect the window  $\MDV(b_{s}\ldots b)$(line~\ref{ln:fcommit}).  

Because the $\MDV$ is not monotone, an earlier candidate may violate the bound while a
later one satisfies it, as the later block lowers the $\MDV$. For example, suppose
$\Vmax=8$ and that the window holds only two candidate blocks after the $\mathrm{tip}$ $b_k$,
with no earlier block contributing (i.e.\ the stored charge is $g=0$): $b_{k+1}=[(A,B,10)]$
and $b_{k+2}=[(B,A,2)]$. The candidate $b_{k+1}$ violates the bound, since the suffix
$\{b_{k+1}\}$ has $\MDV=10>8$. Adding $b_{k+2}$, in which $B$ returns $2$ to $A$, lowers
$A$'s net spending to $8$: both suffixes ending at $b_{k+2}$, namely $\{b_{k+2}\}$ with
$\MDV=2$ and $\{b_{k+1}b_{k+2}\}$ with $\MDV=8$, are within $\Vmax$, so $b_{k+2}$ is
admissible. The validator therefore does not stop at the first violation; it scans all the
candidates in $S_a$, reaches the furthest block $b^*$ that can be finalized (line~\ref{ln:ftrack}), sets it as the new tip, and updates its balance map and the respective charge
$g=\MDV(b_s\ldots b^*)$ (line~\ref{ln:fcommit}).

\begin{algorithm*}[t]
\caption{\sys, run locally by each validator.}\label{alg:viper}
\begin{algorithmic}[1]
\Statex \textbf{Common Variables}
\State $M\gets\emptyset$;\ $g\gets 0$ \label{ln:M} \Comment{balances and $\MDV$ of the finalized blocks in the current window}
\State $Q\gets\emptyset$ \label{ln:Q} \Comment{blocks of the current window}
\State $F\gets\emptyset$;\ $\mathrm{tip}\gets\bot$ \label{ln:F} \Comment{finalized ledger and its tip}
\vspace{10pt}
\Statex \textbf{The update operation}
\Procedure{Apply}{$M,g,tx=(u,v,y),s$} \Comment{$s{=}{+}1$ add a transfer, $s{=}{-}1$ remove it}
  \For{$(w,d)\in\{(u,+s\,y),(v,-s\,y)\}$}
     \State $\mathit{old}\gets M[w]$;\ $\mathit{new}\gets \mathit{old}+d$
     \State $g\gets g+\max(\mathit{new},0)-\max(\mathit{old},0)$
     \State $M[w]\gets\mathit{new}$;\ \textbf{if } $\mathit{new}=0$ \textbf{ then drop } $w$
  \EndFor
  \State \Return $(M,g)$
\EndProcedure
\vspace{10pt}
\Statex \textbf{Slide the window and finalize}
\State \textbf{upon} receiving a certified block $B$ at local time $t$: \label{ln:upon}
  \State \quad $B.t\gets t$;\ $Q.\textsc{pushLast}(B)$ \label{ln:push}
  \Statex \quad\textit{(i) finalize the $\Dstar$-old prefix}
  \While{$Q.\mathrm{first}.t\le t-\Dstar$} \label{ln:agewhile}
     \State $B'\gets Q.\textsc{popFirst}()$
     \If{$B'\in F$} \Comment{its effect is in $(M,g)$}
        \For{$tx=(u,v,y)\in B'$} $(M,g)\gets\Call{Apply}{M,g,(u,v,y),-1}$ \label{ln:ageapply} \EndFor
     \Else{ append $B'$ to $F$;\ $\mathrm{tip}\gets B'$} \label{ln:agefin}
     \EndIf
  \EndWhile \label{ln:ageend}
  \Statex \quad\textit{(ii) finalize up to the furthest admissible block after the tip}
  \State $(\hat M,\hat g)\gets\textsc{Copy}(M,g)$ \label{ln:finit} \Comment{running $\MDV(b_s\ldots b)$}
  \State $\mathrm{far}\gets\mathrm{tip}$;\ $(M_f,g_f)\gets\textsc{Copy}(M,g)$ \label{ln:farinit} \Comment{best admissible tip so far}
  \For{$b$ in $Q$ after $\mathrm{tip}$, in order} \label{ln:ffor}
     \For{$tx=(u,v,y)\in b$} $(\hat M,\hat g)\gets\Call{Apply}{\hat M,\hat g,(u,v,y),+1}$ \EndFor \label{ln:fadd}
     \State $\mathit{valid}\gets(\hat g\le\Vmax)$ \Comment{$\hat g=\MDV(b_s\ldots b)$} \label{ln:fcheck}
     \If{$\mathit{valid}$}
        \State $(M',g')\gets\textsc{Copy}(\hat M,\hat g)$
        \For{$B''$ in $Q$ from the oldest up to the block before $b$} \label{ln:peelfor}
           \For{$tx=(u,v,y)\in B''$} $(M',g')\gets\Call{Apply}{M',g',(u,v,y),-1}$ \EndFor \label{ln:removal}
           \State $\mathit{valid}\gets\mathit{valid}\wedge(g'\le\Vmax)$;\ \textbf{if } $\neg\mathit{valid}$ \textbf{ break} \label{ln:peelcheck}
        \EndFor \label{ln:peelend}
     \EndIf
     \State \textbf{if } $\mathit{valid}$ \textbf{ then } $\mathrm{far}\gets b$;\ $(M_f,g_f)\gets\textsc{Copy}(\hat M,\hat g)$ \label{ln:ftrack} \Comment{remember furthest admissible}
  \EndFor \label{ln:fend}
  \State \textbf{if } $\mathrm{far}\neq\mathrm{tip}$ \textbf{ then } append $Q$ up to $\mathrm{far}$ to $F$;\ $\mathrm{tip}\gets\mathrm{far}$;\ $(M,g)\gets(M_f,g_f)$ \label{ln:fcommit}
\end{algorithmic}
\end{algorithm*}

\section{Analysis}\label{sec:analysis} 
This section proves the guarantees of \sys{} in three parts. \Cref{sec:mdv-props} proves the properties of the $\MDV$ that earlier sections use. \Cref{sec:viper-correct} proves that Algorithm~\ref{alg:viper} implements the sliding-window rule leading to a volume-bounded SMR protocol. \Cref{sec:quorum-gain} combines both parts and bounds the gain of a fork in a quorum-based protocol.

\subsection{Properties of the $\MDV$}\label{sec:mdv-props}
We first prove the closed form of the $\MDV$ of a ledger introduced in \Cref{sec:viper} (\Cref{lem:closed}). We then bound the $\MDV$ of a fork by the sum of the $\MDV$ of its branches, except the branch with the lowest $\MDV$ (\Cref{lem:multi}). Finally, we show that adding or removing a set of blocks $S$ changes the $\MDV$ by $\mathrm{add}(S)$ or $\mathrm{remove}(S)$, which depend only on the clients that appear in $S$ (\Cref{lem:update}).


\begin{lemma}
\label{lem:closed} For every ledger $L$
\[
  \MDV(L)
  =
  \sum_w \max(-\bal(w),0)
  =
  \sum_w \max(\bal(w),0).
\]
\end{lemma}

\begin{proof}
Fix any partition $R=(\Aadv,\Hcli)$. Transfers between two honest clients
cancel when summing their incoming and outgoing values. Consequently,
the net value crossing into $\Hcli$ from $\Aadv$, minus the value
crossing in the opposite direction, is
\[
  B^{R}(L)
  =
  \sum_{w\in\Hcli}
  \bigl(\mathrm{in}(w)-\mathrm{out}(w)\bigr)
  =
  \sum_{w\in\Hcli}-\bal(w).
\]
In particular, for every partition $R$,
\[
  B^{R}(L)
  \leq
  \sum_{w\in\Hcli}\max(-\bal(w),0)
  \leq
  \sum_{w\in C} \max(-\bal(w),0).
\]
Thus, no partition can yield a larger value than
$\sum_{w\in C}\max(-\bal(w),0)$. This bound is attained by taking $\Hcli$ to consist exactly of the
clients with $\bal(w)<0$, and putting all other clients in $\Aadv$. Indeed, for this partition:
\[
  B^{R}(L)
  =
  \sum_{w\in\Hcli}-\bal(w)
  =
  \sum_{w\in C} \max(-\bal(w),0).
\]
Hence the upper
bound is tight, and $\MDV(L)=\sum_w\max(-\bal(w),0)$. Finally, every transfer increases one client's net position and
decreases another's by the same amount. Hence
$\sum_{w\in C}\bal(w)=0$, which implies:
\[
  \sum_w\max(-\bal(w),0)
  =
  \sum_w\max(\bal(w),0).
\]
\end{proof}



\begin{lemma}[$\MDV$ across conflicting ledgers]\label{lem:multi}
For pairwise disjoint ledgers $L_1,\ldots,L_k$, with $s^*=\arg\min_s\MDV(L_s)$,
\[
\MDV(L_1,\ldots,L_k)\;\le\;\sum_{j=1}^{k}\MDV(L_j)-\MDV(L_{s^*}),
\]
and the bound is attained when the same partition maximizes $B^{R}(L_j)$ for every $j\neq s^*$.
\end{lemma}

\begin{proof} For each $j$, clients that do not appear in $L_j$ contribute nothing to $B^{R}(L_j)$, so $\max_{R}B^{R}(L_j)=\MDV(L_j)$, where $R$ ranges over the partitions of $C$. One partition shared by all ledgers gains at most as much as the best partition chosen for each ledger separately. Hence:
\begin{align*}
\MDV(L_1,\ldots,L_k)&=\max_{s}\,\max_{R}\sum_{j\neq s}B^{R}(L_j)\\
&\le\max_{s}\sum_{j\neq s}\max_{R}B^{R}(L_j)\\
&=\max_{s}\sum_{j\neq s}\MDV(L_j)\\
&=\sum_{j=1}^{k}\MDV(L_j)-\min_{s}\MDV(L_s)\\
&=\sum_{j=1}^{k}\MDV(L_j)-\MDV(L_{s^*}).
\end{align*}

For tightness, let one partition $R^*$ attain $B^{R^*}(L_j)=\MDV(L_j)$ for every $j\neq s^*$. Choosing $s=s^*$ and $R=R^*$ gives a gain of exactly $\sum_{j\neq s^*}\MDV(L_j)$, which equals the bound. For example, let the adversarial clients be the same on every ledger, and the honest clients differ across ledgers. For instance, a coalition client $w$ pays $y_j$ to an honest client $h_j$ on ledger $L_j$, with distinct clients $h_1,\ldots,h_k$. Then $\bal_{L_j}(w)=y_j$ and $\bal_{L_j}(h_j)=-y_j$, so $\MDV(L_j)=y_j$ by \Cref{lem:closed}. The partition $\Aadv=\{w\}$, $\Hcli=\{h_1,\ldots,h_k\}$ attains $B^{R}(L_j)=y_j$ on every ledger. If the ledger with the smallest $y_j$ survives, the coalition gains $\sum_jy_j-\min_jy_j$.

\end{proof}




\begin{lemma}[Incremental update]\label{lem:update}
Let $L$ be a ledger and $S$ a set of blocks, disjoint from $L$ when added and included in $L$ when removed. Then
$\MDV(L\cup S)=\MDV(L)+\mathrm{add}(S)$ and
$\MDV(L\setminus S)=\MDV(L)+\mathrm{remove}(S)$, where $\mathrm{add}$ and $\mathrm{remove}$ are as in
Eq.~\eqref{eq:add}--\eqref{eq:remove}.
\end{lemma}
\begin{proof}
We first recall the notation. For a ledger $L$ and a client $w$, $b_L(w)=\mathrm{out}(w)-\mathrm{in}(w)$ is the net spending of $w$ across $L$ (\Cref{sec:model}). For a set of blocks $S$,
$\delta_S(w)=\sum_{(w,v,c)\in S}c-\sum_{(u,w,c)\in S}c$ is the net change of $w$ over the transfers of $S$, where $c$ is the value of a transfer. $A(S)$ is the set of clients that send or receive at least one transfer of $S$, so $\delta_S(w)=0$ for every $w\notin A(S)$.

Net spending is a sum over transfers. Hence, for $S$ disjoint from $L$, $b_{L\cup S}(w)=b_L(w)+\delta_S(w)$ for every client $w$, and $b_{L\cup S}(w)=b_L(w)$ for $w\notin A(S)$. By \Cref{lem:closed}, $\MDV(L)=\sum_w\max(b_L(w),0)$, and the same holds for $L\cup S$. Splitting the sum on $A(S)$,
\begingroup\allowdisplaybreaks
\begin{align*}
\MDV(L\cup S)
&=\sum_{w\notin A(S)}\max(b_L(w),0)\\
&\quad+\sum_{w\in A(S)}\max(b_L(w)+\delta_S(w),0)\\
&=\sum_{w}\max(b_L(w),0)\\
&\quad+\sum_{w\in A(S)}\Bigl(\max(b_L(w)+\delta_S(w),0)\\
&\qquad\qquad\quad-\max(b_L(w),0)\Bigr)\\
&=\MDV(L)+\mathrm{add}(S).
\end{align*}
\endgroup
For $S$ included in $L$, $b_{L\setminus S}(w)=b_L(w)-\delta_S(w)$. The same split with $-\delta_S$ in place of $+\delta_S$ gives
$\MDV(L\setminus S)=\MDV(L)+\mathrm{remove}(S)$.
\end{proof}


\subsection{Correctness of \sys}\label{sec:viper-correct}
We now prove the correctness of \sys. \Cref{lem:apply} shows that \textsc{Apply} performs the  $\mathrm{add}(S)$ and $\mathrm{remove}(S)$ operations. \Cref{lem:invariant} shows that after each event, $(M,g)$ holds the net spending and the $\MDV$ of the finalized blocks in the $\Dstar$--recent window. \Cref{thm:slide} then follows by walking through the checks of Algorithm~\ref{alg:viper}.

\begin{lemma}[\textsc{Apply}]\label{lem:apply}
Called with $s{=}{+}1$, $\textsc{Apply}(M,g,tx,s)$ performs the addition of
Lemma~\ref{lem:update} for the set  $S=\{tx\}$; called with $s{=}{-}1$, it performs
the removal of the same singleton. It preserves $M[w]=b(w)$ and
$g=\sum_w\max(M[w],0)=\MDV$.
\end{lemma}
\begin{proof}
For $S=\{tx=(u,v,y)\}$ we have $A(S)=\{u,v\}$, $\delta_S(u)=y$, $\delta_S(v)=-y$. The loop
sets $M[u]\mathbin{+}=s\,y$ and $M[v]\mathbin{-}=s\,y$, i.e.\ $\pm\delta_S$, and adds
$\max(\mathit{new},0)-\max(\mathit{old},0)$ for each of $u,v$, that is  exactly $\mathrm{add}(S)$
when $s{=}{+}1$ and $\mathrm{remove}(S)$ when $s{=}{-}1$, by Lemma~\ref{lem:update}.
Starting from $( M = \emptyset, g = 0)$ the invariant $g=\sum_w\max(M[w],0)$ holds, and by induction
over the calls it is preserved throughout.
\end{proof}


\begin{lemma}[$\MDV$ invariant]\label{lem:invariant}
After processing each certified block, $(M,g)$ holds the balances and $\MDV$ of the
finalized blocks still in the window; that is, $g=\MDV(b_s\ldots\mathrm{tip})$, where $b_s$
is the oldest block of the window.
\end{lemma}
\begin{proof}
After step~(i) (lines~\ref{ln:agewhile}--\ref{ln:ageend}), by Lemma~\ref{lem:apply}, $(M,g)$
is the $\MDV$ of the finalized blocks still in the window: a $\Dstar$--old finalized block has its
transfers removed (line~\ref{ln:ageapply}), so its effect is removed by $(M,g)$; an aged block that was
not finalized was never in $(M,g)$ and is finalized only by reach (line~\ref{ln:agefin}).
In step~(ii), the running pair $(\hat M,\hat g)$ starts from $(M,g)$ (line~\ref{ln:finit})
and each candidate $b$ adds its transfers (line~\ref{ln:fadd}), so by Lemma~\ref{lem:apply}
$\hat g=\MDV(b_s\ldots b)$ throughout.
The pair $(M_f,g_f)$ stores $(\hat M,\hat g)$ at the
furthest block which can be finalized $\mathrm{far}$ (line~\ref{ln:ftrack}), and the commit
(line~\ref{ln:fcommit}) sets $(M,g)\gets(M_f,g_f)=\MDV(b_s\ldots\mathrm{far})$. Hence the
invariant holds throughout.
\end{proof}


\begin{theorem}[Sliding window]\label{thm:slide}
\sys's finalization rule, as presented in Algorithm~\ref{alg:viper}, satisfies (i) \textsc{volume
bound}, (ii) \textsc{optimality}  and (iii)
\textsc{irrevocability}.
\end{theorem}
\begin{proof}

\emph{(i) Volume bound.} 
Each event first removes the $\Dstar$--old blocks
(lines~\ref{ln:agewhile}--\ref{ln:ageend}). A $\Dstar$--old block that was finalized has its transfers removed from $(M,g)$ (line~\ref{ln:ageapply}). By \Cref{lem:update,lem:apply}, $g$ then equals $\MDV(b_s\ldots\mathrm{tip})$, where $b_s$ is the oldest block left in the window. If there were no $\Dstar$--old blocks to remove, $b_s$ is the oldest block left in the window from the previous check ( Lemma~\ref{lem:invariant}). Therefore, before checking a candidate block, what is stored is $(\hat M,\hat g)=(M,g)=
\MDV(b_s\ldots\mathrm{tip})$, and for each candidate $b$ in order $\hat g=\MDV(b_s\ldots b)$
(line~\ref{ln:fadd}). To check whether each subledger $b_m\ldots b$ stays within the $\Vmax$ capacity, the validator removes the set of blocks in $b_s\ldots b_{m-1}$
(lines~\ref{ln:peelfor}--\ref{ln:peelend}), which by
Lemma~\ref{lem:update} gives $g'=\MDV(b_m\ldots b)$. Thus $b$ is marked valid (line~\ref{ln:ftrack}) iff
$\hat g\le\Vmax$ and every $g'\le\Vmax$, i.e.\ every suffix $b_m\ldots b$ is within $\Vmax$.

\emph{(ii) Optimality.} The loop checks every candidate in $S_a$ in order and keeps
$\mathrm{far}$ as the furthest valid one, so $\mathrm{far}$ is the longest block $b_k$
with $\MDV(b_m\ldots b_k)\le\Vmax$ for every $m \leq k$ in the window, as required by 
Definition~\ref{def:slide}. It is maximal: a later tip $b_{k'}$ has some suffix
$\MDV(b_m\ldots b_{k'})>\Vmax$ for some $m \leq k'$, otherwise $b_{k'}$ would have also passed the checks.  

\emph{(iii) Irrevocability.} $F$ is only ever appended to
(lines~\ref{ln:agefin},~\ref{ln:fcommit}), and an already-finalized block is never reverted.  

\end{proof}

\subsection{The gain of a fork in quorum-based protocols}\label{sec:quorum-gain} 

We now bound the gain of a fork when \sys{} runs on top of a quorum-based protocol with $n$ validators and quorum size $q$. Every correct validator runs \sys{} with capacity $\Vmax$. When a validator finalizes a block, it signs a \emph{finality vote} for the block and broadcasts it, to enforce \sys's rule on the client side. A correct validator casts finality votes only for blocks that \sys{} has finalized, and hence only on one branch. A client accepts a block once it carries finality votes from $q$ validators. If the coalition controls fewer than $q$ validators, at least one correct validator has then finalized that block.

\begin{theorem}[Gain of a fork]\label{thm:quorum}
Let a coalition control fewer than $q$ validators, and let $x$ of them cast finality votes on more than one branch. If $x<2q-n$, the coalition cannot fork. Otherwise, a fork has at most $k=\lfloor (n-x)/(q-x)\rfloor$ branches, and under fair settlement and bounded fluctuation the coalition gains at most $(k-1)\Vmax$ from it. The bound is tight.
\end{theorem}

\begin{proof}
\emph{Number of branches.} A correct validator casts finality votes on one branch only, and so does every coalition validator outside the $x$. A branch that clients accept carries $q$ finality votes, at most $x$ of which come from validators that vote on several branches. The $k$ branches therefore need $k(q-x)$ distinct other validators, so $k(q-x)\le n-x$. If $x<2q-n$, then $2(q-x)>n-x$, so $k\le 1$ and there is no fork.

\begin{figure*}[!t]
    \centering
    \includegraphics[width=0.8\linewidth]{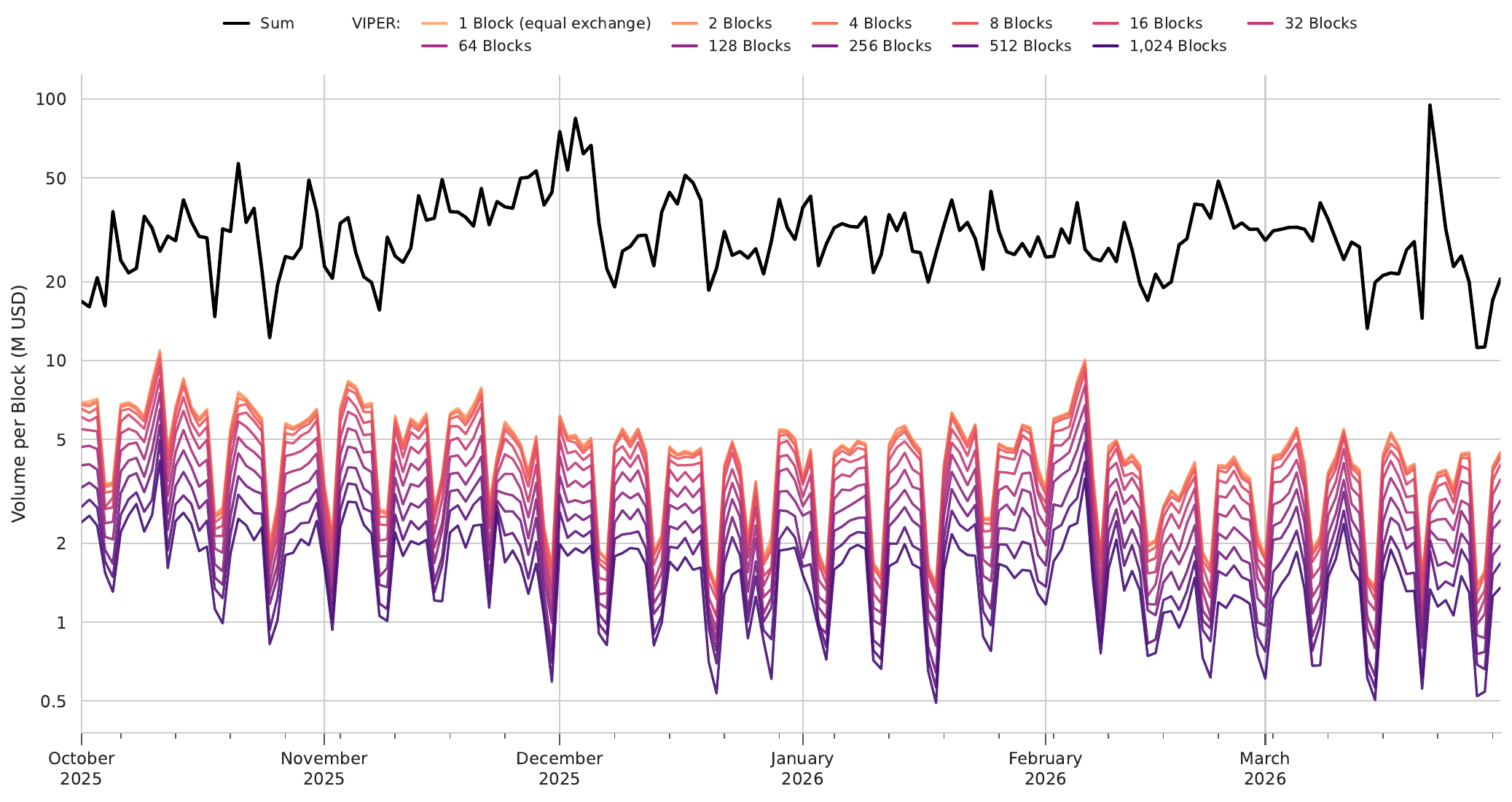}
    \caption{Daily volume per block in the gross sum and counted by \sys for intervals of 1 to 1{,}024 blocks, from October 2025 to March 2026.}
    \label{fig:avgvolume}
\end{figure*}

\emph{The fork.} Since the coalition holds fewer than $q$ validators, every block that clients accept on branch $j$ was finalized by at least one correct validator. Let $p_j$ be the correct validator that finalized the most blocks of branch $j$, and let $L_j$ be its finalized blocks after the common prefix. Every block of $L_j$ was certified no earlier than the first conflicting block, and $p_j$ stops finalizing within the detection bound $\Dstar$ of that block. Hence $L_j$ is a suffix of the $\Dstar$--recent finalized blocks of $p_j$ when $p_j$ last finalizes, and has $\MDV$ at most $\Vmax $ by \Cref{thm:slide}.

Let some branch $s$ survive and let $R$ be any partition of the clients. The coalition gains at most $\sum_{j\neq s}B^{R}(L_j)\;\le\;\sum_{j\neq s}\MDV(L_j)\;\le\;(k-1)\Vmax$.

\emph{Tightness.} Let all transfers be in the native token. Let the coalition consist of the $x$ validators, and split the $n-x$ correct validators into $k$ groups of at least $q-x$ each, which $k(q-x)\le n-x$ allows. On branch $j$, a coalition client pays $\Vmax$ to a distinct honest client $h_j$, which releases $\Vmax$ off-chain. Each branch has $\MDV=\Vmax$, so \sys{} finalizes it. One branch survives, and the coalition keeps the off-chain value of the other $k-1$ branches, i.e., $(k-1)\Vmax$.
\end{proof}

\begin{corollary}[Unprofitable forks]\label{cor:capacity}
Every validator that casts finality votes on two branches forfeits its stake $D$ (since no correct validator signs for conflicting blocks). If $\Vmax< D\cdot\min\{2q-n,\,(q-1)/(n-q)\}$, no fork is profitable. In particular, $\Vmax<2D$ suffices for $n=3f+1$ and $q=2f+1$, and $\Vmax<4D$ for $n=5f+1$ and $q=4f+1$.
\end{corollary}

\begin{proof}
A fork needs $x\ge 2q-n$, and the coalition forfeits $xD$. Since $k-1\le (n-q)/(q-x)$, the fork is unprofitable if $(n-q)\Vmax< x(q-x)D$ for every $x$ with $2q-n\le x\le q-1$. The right-hand side is concave in $x$, so it is smallest at $x=2q-n$ or $x=q-1$, which gives the condition.
\end{proof}

\section{Evaluation}
\label{sec:evaluation}

We quantify the advantage of \sys by comparing its volume to the gross value on Ethereum transaction data from October 2025 to March 2026. On Ethereum, value moves not only in the native currency but also in tokens such as stablecoins, so in addition to ETH we track the transfer events of the twenty most traded tokens and value them at their daily closing prices, i.e., with $\rho_\tau = 0$. Adding further tokens did not noticeably change the results.

We evaluate \sys over intervals of $\{1, 2, 4, 8, 16, 32, 64, 128, 256, 512, 1024\}$ blocks. The intervals fall into three groups. A single block is the baseline: here \sys only filters out atomic exchanges within one transaction or block, such as DEX trades and flash loans. Intervals up to 32 blocks fall within one epoch: Ethereum finalizes whole epochs of 32 slots at once, so an epoch enters and leaves \sys as one atomic unit, corresponds to a single block in \Cref{def:slide}, and we compute $\MDV$ over the whole interval. Longer intervals span several windows, e.g., two for 64 blocks, and only there does the dynamic algorithm come into play: for these, we compute the maximum $\MDV$ over all suffixes of the interval, which is the capacity the sliding-window rule of \Cref{def:slide} requires.

We implemented \sys in C++\footnote{Data available at \url{https://anonymous.4open.science/r/viper-data} and code at \url{https://anonymous.4open.science/r/viper-algorithm}.} and ran all experiments in a single thread on an Apple MacBook Pro with an M2 chip.

\subsection{Volume advantage}

\Cref{fig:avgvolume} shows the average volume per block in million USD from October 2025 to March 2026, as counted by the gross value (black) and by \sys with intervals from 1 to 1{,}024 blocks (light to dark). Each value is the total $\MDV$ of the intervals that end on that day, divided by the number of blocks they contain. The gross value lies mostly between 15 and 50 million USD per block, with peaks of up to 100 million USD. For a single block, \sys counts between 1 and 10 million USD, and for 1{,}024 blocks between 0.5 and 5 million USD. The volume counted by \sys follows a weekly cycle and drops by up to $3\times$ on weekends, while the gross value varies far less over the week.




\subsection{Percentiles}

\begin{table*}[!ht]
\centering
\caption{Reduction factor of \sys over the gross value per chunk of 1{,}024 blocks (32 epochs) from October 2025 to March 2026. Top 10\% is the average over the 10\% of chunks with the largest factor, and Overall the average over all chunks, both as the ratio of the total gross value to the total volume counted by \sys.}
\label{tab:intervals}
\begin{tabular}{lrrrrrrr}
\toprule
Interval & P50 & P75 & P90 & P95 & P99 & Top 10\% & Overall \\
\midrule
1 block       &  7.1 & 11.3 & 18.3 & 23.1 &  40.5 & 26.0 &  7.0 \\
2 blocks      &  7.1 & 11.4 & 18.4 & 23.4 &  40.8 & 26.3 &  7.1 \\
4 blocks      &  7.2 & 11.6 & 18.7 & 23.7 &  41.7 & 26.8 &  7.2 \\
8 blocks      &  7.5 & 12.0 & 19.6 & 24.5 &  43.2 & 27.9 &  7.4 \\
16 blocks     &  8.0 & 12.8 & 20.9 & 25.8 &  45.6 & 30.0 &  8.0 \\
32 blocks     &  8.9 & 14.3 & 23.3 & 28.0 &  51.4 & 32.6 &  9.0 \\
64 blocks     & 10.3 & 16.4 & 26.1 & 31.8 &  59.2 & 37.0 & 10.4 \\
128 blocks    & 12.1 & 19.0 & 30.4 & 36.7 &  68.5 & 43.1 & 12.1 \\
256 blocks    & 14.3 & 22.4 & 35.2 & 42.3 &  77.2 & 49.9 & 14.3 \\
512 blocks    & 17.0 & 26.2 & 40.3 & 49.6 &  88.9 & 56.5 & 16.8 \\
1{,}024 blocks& 20.1 & 31.4 & 46.4 & 58.1 & 103.5 & 65.7 & 20.0 \\
\bottomrule
\end{tabular}
\end{table*}

\Cref{tab:intervals} shows the distribution of the reduction factor from October 2025
to March 2026. We cut the blocks into chunks of 1{,}024 blocks, about 3.4 hours, and
compare all intervals on the same chunks. Each chunk consists of whole intervals of
every length, and its factor is the gross value of the chunk divided by the total
$\MDV$ of these intervals, both per block. Netting a single block already reduces the
volume by $7\times$ overall. Longer intervals add little up to 8 blocks, but from one
epoch on, every doubling of the interval raises the factor by 15 to 19\%. With an
interval of 1{,}024 blocks, \sys counts $20\times$ less volume than the gross value,
and a protocol can therefore finalize $20\times$ more volume with the same stake. The
factor varies strongly between chunks. In the 10\% of chunks with the largest factor,
\sys reduces the volume by $26\times$ for a single block and by $66\times$ for
1{,}024 blocks. At 1{,}024 blocks, one chunk in a hundred exceeds $100\times$.

\subsection{Cost of \sys}

\begin{table}[!t]
\centering
\caption{Processing time per block in ms on 1{,}000 consecutive blocks after each of the Pectra and Fusaka hard forks.}
\label{tab:performance}
\resizebox{\columnwidth}{!}{%
\begin{tabular}{lrrrrrr}
\toprule
 & \multicolumn{3}{c}{Pectra} & \multicolumn{3}{c}{Fusaka} \\
\cmidrule(lr){2-4}\cmidrule(lr){5-7}
Approach & Mean & P50 & P99 & Mean & P50 & P99 \\
\midrule
Gross sum & 0.001 & 0.001 & 0.004 & 0.002 & 0.002 & 0.004 \\
\midrule
\multicolumn{7}{l}{\sys, interval of} \\
\quad 1 block & 0.23 & 0.22 & 0.41 & 0.27 & 0.25 & 0.59 \\
\quad 32 blocks (1 epoch) & 1.2 & 1.1 & 4.1 & 1.7 & 1.5 & 5.0 \\
\quad 320 blocks (10 epochs) & 29.3 & 29.0 & 37.3 & 38.6 & 38.6 & 50.3 \\
\quad 3{,}200 blocks (100 epochs) & 267.3 & 266.3 & 288.5 & 492.4 & 489.4 & 537.4 \\
\bottomrule
\end{tabular}%
}
\end{table}

We measured the processing time on 1{,}000 consecutive blocks after each of the two most recent hard forks, Pectra (blocks 22{,}432{,}084 to 22{,}433{,}083, May 2025) and Fusaka (blocks 23{,}936{,}694 to 23{,}937{,}693, December 2025). \Cref{tab:performance} shows the results. As a baseline, just summing the gross value of a block, takes about 2\,$\mu$s. Netting a single block with \sys takes about 0.25\,ms, and a window of one epoch about 1.5\,ms. The cost grows linearly with the interval length, since checking a candidate block removes every earlier block of the window from a copy of the balance map, one block at a time (\Cref{alg:viper}). Even for an interval of 100 epochs, \sys processes 99\% of the blocks within 0.54\,s, below 5\% of Ethereum's 12\,s slot time on a single thread. On the more recent Fusaka blocks, which carry on average more transactions, \sys takes $1.2\times$ to $1.8\times$ longer than on the Pectra blocks.




\subsection{Summary}

Over the evaluated period, \sys counts $9\times$ less volume than the gross value for an interval of one epoch, and $20\times$ less for an interval of 1{,}024 blocks. The advantage is unevenly spread. In the 10\% of chunks with the largest factor, \sys counts $33\times$ less volume for one epoch and $66\times$ less for 1{,}024 blocks. A volume-bounded protocol such as CoBRA can use this reduction in two ways. For the same volume, it can require a correspondingly smaller deposit from each validator. For the same deposit, it can finalize correspondingly more volume before it has to delay finality. Both come at a small cost, since even for an interval of 100 epochs, \sys processes 99\% of the blocks in under 5\% of the slot time.

\section{Discussion}
\label{sec:discussion} 

\subsection{Complex transactions}
Most transactions can be written as a set of simple transfers. We give some examples.

\begin{itemize} 
\item \emph{Multi-input / multi-output transfers.} A transaction that moves value from
several senders to several receivers at once is the set of simple transfers it induces
between clients. Only their net per-client effect enters the $\MDV$, so any decomposition
with the same net effect gives the same bound.
\item \emph{Smart-contract calls.} A call changes the token balances of the accounts it
touches and we take the simple transfers to be those net balance changes. Internal steps or events that net to zero carry no value and are ignored. Reading these changes requires evaluating the call, which the validator already does to execute it.
If a smart contract releases money only at a future point to a client we assume that it will trigger a transfer at the release time where its value can then be captured by \sys.
\item \emph{Swaps.} A swap is two simple transfers in opposite tokens between a client
and the pool, with the pool treated as a client; its net spending enters the $\MDV$ like
any other. Cross-chain atomic swaps additionally net out their off-chain leg.
\end{itemize}

\subsection{Unpriced transfers}
The value of type-3 transfers (NFTs, illiquid tokens, contract interactions) cannot be reliably estimated. Valuing them at $0$ value, instead, would let a fork double-spend an arbitrarily valuable asset without the bound noticing. A client who receives a Type-3 transfer therefore treats the transfer as final only once $2\Delta$ have passed since its block was certified, and no conflicting certificate has been observed. If the block is certified at time $t$, every correct validator holds its certificate by $t+\Delta$, and from then on none finalizes a conflicting block. A conflicting block that a correct validator finalizes is therefore certified before $t+\Delta$, and its certificate reaches every correct validator by $t+2\Delta$. If none has arrived by then, no fork can revert the transfer.

This rule allows \sys to leave Type-3 transfers out of $\Tstar(L)$, so that they do not consume capacity. No honest client releases value against a Type-3 transfer while a fork can still revert it. A coalition therefore gains nothing by double-spending a Type-3 asset, and validators have no incentive to fork for one. That way clients that receive Type-1 and Type-2 transfers, can ignore Type-3 transactions, use \sys's rule and finalize before $\Dstar$ elapses.

\subsection{Generalizing the technique.} Following the ABC transformation~\cite{abc}, we can apply \sys{} to any SMR protocol $\Pi$, not only quorum-based ones, assuming a public key infrastructure. We add a finality phase on top of $\Pi$. Each validator runs \sys{} on the blocks that $\Pi$ confirms locally, signs the blocks that \sys{} finalizes, and broadcasts its signatures. A correct validator signs at most one block per height, and a block is final for clients once it carries $\theta$ of $n$ signatures. $\Pi$ may be a longest-chain protocol~\cite{nakamoto2008bitcoin,bitcoinproperties}, a DAG protocol~\cite{narwhal,bullshark}, or the sequencer of a layer-2 system~\cite{arbitrum}.

The guarantees of \sys{} carry over with the threshold $\theta$ in place of the quorum size $q$. Consider a coalition of $x<\theta$ validators. A final block carries the signatures of at least $\theta-x$ correct validators, each of whom finalized it before signing. Every branch that clients accept therefore exposes at most $\Vmax$, as in \Cref{sec:quorum-gain}. The coalition sustains at most $(n-x)/(\theta-x)$ branches, and none if $x<2\theta-n$, so a fork has an $\MDV$ of at most $\frac{n-\theta}{\theta-x}\Vmax$. Two conflicting final blocks identify at least $2\theta-n$ validators that signed both, so the capacity that makes a fork unprofitable is that of \Cref{sec:quorum-gain} with $q$ replaced by $\theta$. A larger $\theta$ makes forks need larger coalitions, while a smaller $\theta$ tolerates more unresponsive validators.

\subsection{Probabilistic networks}
We assumed a synchrony bound, so that every correct validator detects a fork within $\Dstar$. Under weaker network models, detection becomes probabilistic. In probabilistic synchrony~\cite{zlb, guo2019synchronous}, the coalition can partition the correct validators, but each attack succeeds only with some probability. In the random asynchronous model~\cite{danezis2025byzantine}, delays are unbounded, but messages are delivered in a random order rather than one chosen by the adversary. In both models, the evidence of a fork, i.e., two conflicting certificates, reaches every correct validator within a window $W$ except with probability $\varepsilon$. The volume bound then holds per window with probability $1-\varepsilon$, and only in the $\varepsilon$ event can a fork expose more than $\Vmax$. A longer window lowers $\varepsilon$ at the cost of slower finality.

\section{Conclusion and Future Work}
\label{sec:conclusion}

Capping the value at risk is what makes forks unprofitable for rational validators. Measured as the gross sum of all transfers, however, this cap delays finality far beyond what security requires. We showed that what a fork can double-spend is bounded by the maximum double-spend value (MDV), the sum of the positive net spending positions of the clients. This holds whenever honest clients release goods or services of equal value for the transfers they receive. \sys enforces this bound over a sliding attack window, and no rule with the same guarantee finalizes more. On Ethereum, the $\MDV$ is up to $20\times$ smaller than the gross sum: the same stake secures an order of magnitude more volume, at an overhead well below the slot time (about 1.5\,ms per block for a window of one epoch, compared with a 12\,s slot). Beyond Ethereum, \sys applies to any protocol with a signed finality phase, and any protocol that bounds, compares or compensates a value at risk can adopt the $\MDV$ in place of the gross sum.

Several directions remain open. First, under probabilistic network models, the volume bound holds only with high probability, and its trade-off with the latency of finality remains to be quantified. Second, unpriced assets such as NFTs become final only after the attack window, and pricing them safely remains an open problem. Finally, the $\MDV$ bounds the total loss of honest clients, and the clients that signed conflicting transfers can be identified. However, the protocol cannot observe which recipients released off-chain value, nor which of them collude with the coalition. Reimbursing exactly the harmed clients from the slashed stake therefore remains open.

\section{Ethical Considerations}
\label{sec:ethics}

This work proposes a defense and does not disclose vulnerabilities in deployed systems. Our evaluation uses only public Ethereum transaction data and token prices, involves no human subjects, and reports aggregate statistics only. A potential harm arises if a protocol adopts the $\MDV$ in a setting where honest clients release goods or services worth more than the transfers they receive. In this case, honest clients could lose more than the capacity in a fork, which is why we state this assumption explicitly in \Cref{sec:model}.

\section{Acknowledgments}

We used Claude (Anthropic) to review the manuscript and to double-check definitions and proofs for consistency. We also used it to help produce the plotting scripts for the figures, to port parts of the implementation between programming languages, and to work with the APIs used for data collection. The authors reviewed and verified all output manually and take full responsibility for the content of this paper.
\section{Acknowledgements}
This work was partially supported by the Austrian Science Fund (FWF)
through the SFB SpyCode project (F8512-N), and by the
Vienna Science and Technology Fund (WWTF) through the project 10.47379/ICT22045. 
\bibliographystyle{IEEEtran}
\bibliography{bib}


\end{document}